\documentclass[aps,prl,twocolumn,nobibnotes,superscriptaddress,bibliography,raggedbottom]{revtex4-2}
\usepackage{amsmath}
\usepackage{amssymb}
\usepackage{amsfonts}
\usepackage{bm}
\usepackage{mathrsfs}
\usepackage{wasysym}
\usepackage{esint}
\usepackage{dcolumn}
\usepackage{longtable}
\usepackage{multirow}
\usepackage{varwidth}
\usepackage{xspace}
\usepackage{graphicx}
\usepackage{xcolor}
\usepackage{microtype}
\usepackage[colorlinks=true, letterpaper=true, pdfstartview=FitV, linkcolor=blue, citecolor=blue, urlcolor=blue]{hyperref}
\usepackage{braket}

\makeatletter
\providecommand{\tabularnewline}{\\}
\newenvironment{cellvarwidth}[1][t]
    {\begin{varwidth}[#1]{\linewidth}}
    {\@finalstrut\@arstrutbox\end{varwidth}}
\makeatother

\begin{document}
\title{Surface Odd-Wave Magnetism}

\author{Jiangtao Yu}
\affiliation{Institute for Superconducting and Electronic Materials, Faculty of Engineering and Information Sciences, University of Wollongong, Wollongong 2500, Australia}

\author{Jin Cao}
\email{caojin.phy@gmail.com}
\affiliation{Research Laboratory for Quantum Materials, Department of Physics and Materials, The Hong Kong Polytechnic University, Hong Kong SAR, China}

\author{Shifeng Qian}
\email{qiansf@ahnu.edu.cn}
\affiliation{Anhui Province Key Laboratory for Control and Applications of Optoelectronic Information Materials, Department of Physics, Anhui Normal University, Wuhu, Anhui 241000, China}

\author{Zeying Zhang}
\affiliation{College of Mathematics and Physics, Beijing University of Chemical Technology, Beijing 100029, China}

\author{Zhenxiang Cheng}
\affiliation{Institute for Superconducting and Electronic Materials, Faculty of Engineering and Information Sciences, University of Wollongong, Wollongong 2500, Australia}

\author{Xiaotian Wang}
\email{xiaotianw@uow.edu.au}
\affiliation{Institute for Superconducting and Electronic Materials, Faculty of Engineering and Information Sciences, University of Wollongong, Wollongong 2500, Australia}

\begin{abstract}
The $p$-wave magnets, characterized by zero magnetization and odd-parity nonrelativistic spin splitting (NSS), offer new opportunities for electronics and spintronics, yet their realization remains a challenge. Here we show that odd-wave magnetism can be realized at surfaces of noncollinear antiferromagnets with vanishing bulk NSS. The surface magnetism in coplanar and noncoplanar antiferromagnets is classified based on the parity of the surface NSS. In doing so, we enumerate the spin space groups (SSGs) that support surface odd-wave magnetism, including both coplanar and noncoplanar SSGs. The noncollinear antiferromagnets can also support surface magnetism with purely even parity or hybrid parity. Multiple types of surface magnetism with well-defined parity can emerge on different surfaces of a single material. The emergence of surface odd-wave magnetism is confirmed in the coplanar antiferromagnet CuSe$_{2}$O$_{5}$ and in a noncoplanar model system, both of which exhibit a leading order $p$-wave pattern of surface NSS. We also suggest 96 additional coplanar and 38 noncoplanar antiferromagnets as candidates for surface odd-wave magnetism. Our results extend the playground of $p$-wave magnetism and provide guidance for realizing unconventional surface magnetism in noncollinear antiferromagnets. 
\end{abstract}

\maketitle

Altermagnets are a distinct class of collinear magnets that exhibit even-parity nonrelativistic spin splitting (NSS) despite their compensated magnetization~\cite{Wu2007Fermi,Yuan2020Giant,Smejkal2022conventional,Bai2024Altermagnetism,Liu2025Different,Jungwirth2025Altermagnetism,Song2025Altermagnets,Jungwirth2026Symmetry}. 
This combination makes them a promising platform for investigating electronic and spintronic effects in compensated magnets~\cite{Smejkal2020Crystal,GonzalezHernandez2021Efficient,Shao2021Spin,Smejkal2022Giant,Karube2022Observation,Bai2022Observation,Ouassou2023dc,Han2024Electrical,Zhou2025Manipulation,Gu2025Ferroelectric,Chen2025Electrical,Guo2025Magnetic,Lin2025Coulomb,Monkman2026Persistent,Li2026Spin,Yang2026Altermagnet,Chen2026rise}. 
Recent advances in spin space group (SSG)~\citep{Xiao2024Spin,Chen2024Enumeration,Jiang2024Enumeration} have further extended compensated magnets with non-vanishing NSS to noncollinear magnets~\citep{Zhu2024Observation,Song2026Unified,Liu2026Symmetry,Chen2026rise}. In particular, SSG symmetry can protect unconventional odd-parity NSS~\citep{Hellenes2024P,Brekke2024Minimal,Yamada2025metallic,Yu2025Odd,Song2025Electrical,Cheng2026Evidence,LuoSpin}, with $p$-wave being the leading order. Odd-parity magnets have been explored for a range of functionalities~\cite{GonzalezHernandez2024Non,Brekke2024Minimal,Song2025Electrical,Chakraborty2025Highly,Ezawa2026Nonlinear}, including tunneling magnetoresistance, multiferroicity, and electrically and thermally driven spin transport. Despite recent experimental reports of $p$-wave magnetism~\citep{Song2025Electrical,Yamada2025metallic,Cheng2026Evidence}, realizing odd-parity magnetism in a broader range of materials remains a central challenge.

Recent studies have identified the surfaces of conventional collinear antiferromagnets as a route to altermagnetism~\citep{Lange2026Emergent,Hu2026Emergent,Sorn2025Antichiral,Jana2025Layered,Wan2025Altermagnetism,Lounis2026dwave,Sun2026Anisotropic,Leeb2026Topologically,Sorn2026Projected,Chen2026Topological,Belashchenko2026Roughness,JaeschkeUbiergo2026Emergence} for several reasons. First, surface termination can naturally break the symmetry, such as the antiunitary inversion symmetry that enforces bulk spin degeneracy, allowing even-parity NSS at certain surfaces. Second, compared to the proposed altermagnetic materials~\cite{Bai2024Altermagnetism}, experimentally confirmed altermagnets are still rare. The conventional antiferromagnets with vanishing NSS exist in a broad variety of materials~\citep{Baltz2018Antiferromagnetic,Gallego2016MAGNDATA}, so realizing altermagnetism based on established antiferromagnetic materials is valuable. Third, surface and interface can influence magnetic properties and transport~\cite{Manchon2019Current,Bhowal2025Emergent,Hu2026Emergent,Lange2026Emergent}, making the surface NSS relevant to spintronic applications. However, unconventional surface magnetism in collinear antiferromagnets is limited to even parity. This naturally raises a question: Can the odd-parity NSS emerge at the surface of antiferromagnets with vanished NSS in the bulk? What is the guiding principle for realizing this unconventional surface magnetism? 

In this Letter, we propose that surface odd-wave magnetism can emerge in noncollinear antiferromagnets, where surface termination lowers the symmetry in bulk, resulting in odd-parity NSS. The surface magnetism is classified according to the parity of the surface NSS. In this classification, the parity is determined solely by the subgroup of the surface SSG that contains the momentum-preserve and momentum-reverse operations. For a surface with well-defined NSS parity, the momentum-preserve operations and one representative momentum-reverse operation are sufficient to determine its parity class. We then establish a symmetry criterion and apply it to both coplanar and noncoplanar SSGs up to 12 times of crystal unit cell. We focus on cases that forbid bulk NSS and enforce compensated surface magnetization. As a result, we identify 727 coplanar SSGs and 3884 noncoplanar SSGs that support surface odd-wave magnetism. The surfaces of noncollinear antiferromagnets can also exhibit purely even-parity or hybrid-parity NSS. Multiple types of NSS can appear on different surfaces of a single material. As examples, we confirm surface odd-wave magnetism in the coplanar antiferromagnet CuSe$_{2}$O$_{5}$ and in a noncoplanar model. Our results provide guidance for realizing unconventional surface magnetism in noncollinear antiferromagnets.

\begin{figure}
\begin{centering}
\includegraphics[width=9cm]{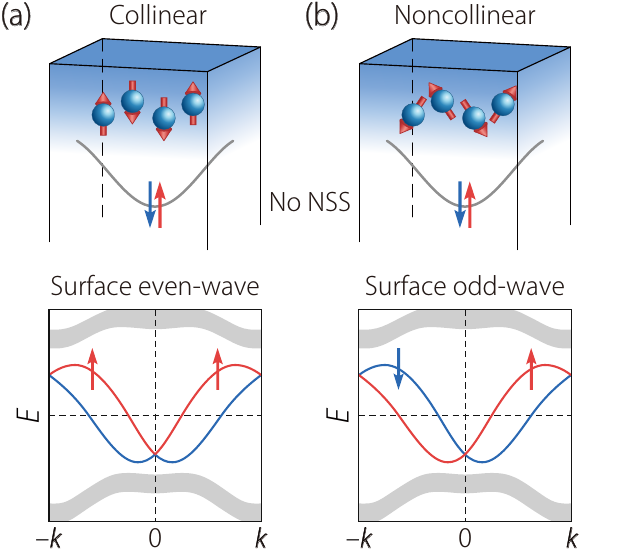}
\par\end{centering}
\caption{\label{fig1}Schematic of surface odd-wave magnetism in noncollinear antiferromagnets. In both panels, SSG symmetries enforce bulk spin degeneracy in the nonrelativistic limit, and surface termination can lift this degeneracy. (a) In a collinear antiferromagnet, any emergent surface NSS is even under reversal of the in-plane momentum, giving rise to surface even-wave magnetism. (b) In a noncollinear antiferromagnet, surface odd-wave magnetism can emerge.}
\end{figure}

\textcolor{blue}{\textit{Symmetry consideration}}---Consider a three-dimensional compensated antiferromagnet whose bulk band structure has no NSS due to SSG symmetries. In collinear magnets, the absence of NSS is enforced by either antiunitary inversion or antiunitary translation symmetry. This occurs in 769 of the 1421 collinear SSGs. In coplanar and noncoplanar magnets, there are over $10000$ SSGs exhibiting vanished NSS, which are the central focus of this work. 

Surface termination generally lowers the bulk symmetry. If NSS is symmetry-allowed at the surface, unconventional magnetism can emerge solely at the surface of a conventional antiferromagnet. A symmetry operation $g$ in the bulk SSG takes the form $\{XU\|R|\tau\}$, where $X$ denotes whether the operation includes time reversal $T$, $U$ is a spin rotation, and $\{R|\tau\}$ is a spatial operation. For a surface with normal $\boldsymbol{n}$, the surface SSG $G_{\boldsymbol{n}}$ consists of the bulk operations that preserve the surface. Specifically, a bulk operation $g$ belongs to $G_{\boldsymbol{n}}$ if $R\boldsymbol{n}=\boldsymbol{n}$ and the translation $\tau$ lies in the surface plane. The symmetry constraints on the surface NSS follow from $G_{\boldsymbol{n}}$. In the surface Brillouin zone, the symmetry-allowed NSS obeys
\begingroup
\addtolength{\abovedisplayskip}{-4pt}
\begin{equation}
	D_{g}\Delta\boldsymbol{s}\left(g^{-1}\boldsymbol{k}\right)
	= \Delta\boldsymbol{s}\left(\boldsymbol{k}\right),\label{eq1}
\end{equation}
\endgroup
where $D_g$ is the rotation matrix of $g$ in spin space, and $\det D_g=-1$ indicates that $g$ includes time reversal. We note that the spatial part of any spin-only group operation is identity, which always preserves surface. In collinear magnets, the spin-only group constrains any nonzero surface NSS in the form of even parity (see Fig.~\ref{fig1}). This restriction is lifted in noncollinear magnets, allowing enriched unconventional surface magnetism. 

The surface NSS in noncollinear magnets with well-defined parity can be classified into four cases: (i) purely odd parity, where $\Delta\boldsymbol{s}\left(\boldsymbol{k}\right)=-\Delta\boldsymbol{s}\left(-\boldsymbol{k}\right)$, (ii) purely even parity, where $\Delta\boldsymbol{s}\left(\boldsymbol{k}\right)=\Delta\boldsymbol{s}\left(-\boldsymbol{k}\right)$, (iii) hybrid parity, where each nonzero component has definite parity and both even and odd components are present, and (iv) vanishing NSS. The classification is determined by the subgroup $H_{\boldsymbol{n}}$ of $G_{\boldsymbol{n}}$ formed by operations that either preserve $\boldsymbol{k}$ or map it to $-\boldsymbol{k}$. We write $H_{\boldsymbol{n}}=H_{\boldsymbol{n},0}+H_{\boldsymbol{n},1}$, where $H_{\boldsymbol{n},0}$ is the subgroup of momentum-preserve operations and $H_{\boldsymbol{n},1}$ consists of momentum-reverse operations. We note that for a well-defined parity of NSS, there must exist at least one momentum-reverse operation $h$, and it is straightforward to verify that in this case, $H_{\boldsymbol{n},1}$ is given by $hH_{\boldsymbol{n},0}$, where $h$ is a representative momentum-reverse operation. Thus, $H_{\boldsymbol{n},0}$ and one representative momentum-reverse operation $h$ suffice to determine the nonzero surface NSS and its parity. 

The momentum-preserve operations $g$ in $H_{\boldsymbol{n},0}$ impose the constraint
\begin{equation}
\left(D_{g}-1\right)\Delta\boldsymbol{s}\left(\boldsymbol{k}\right)=0.\label{symmH0}
\end{equation}
The representative momentum-reverse operation $h$ further requires 
\begin{equation}
D_{h}\Delta\boldsymbol{s}\left(h^{-1}\boldsymbol{k}\right)=D_{h}\Delta\boldsymbol{s}\left(-\boldsymbol{k}\right)=\Delta\boldsymbol{s}\left(\boldsymbol{k}\right).
\end{equation}
For the odd-parity part of NSS, this condition gives
\begin{equation}
\left(D_{h}+1\right)\Delta\boldsymbol{s}\left(\boldsymbol{k}\right)=0.
\end{equation}
Then, one can define a linear map $K_{o}$, which in matrix form is given by 
\begin{equation}
K^{T}_{o}=\left(D^{T}_{h}+1,D^{T}_{g}-1,\cdots\right),
\end{equation}
where the blocks correspond to one representative momentum-reverse operation $h$ and all momentum-preserve operations $g$. The kernel of $K_o$ gives the subspace of the odd-parity component, with dimension $d_o$. Similarly, the even-parity subspace is the kernel of $K_e$, whose matrix form is given by 
\begin{equation}
K^{T}_{e}=\left(D^{T}_{h}-1,D^{T}_{g}-1,\cdots\right),
\end{equation}
with dimension $d_e$. The sum $d_e+d_o$ gives the dimension of the symmetry-allowed subspace of NSS at generic surface in-plane momentum. The symmetry allows purely odd parity if $d_o>0$ and $d_e=0$, purely even parity if $d_e>0$ and $d_o=0$, and hybrid parity if both $d_o$ and $d_e$ are nonzero. The NSS vanishes if $d_e=d_o=0$.

A compensated bulk antiferromagnet can have a net surface magnetization. Here we restrict our analysis to surfaces with compensated magnetization, which is of particular interest. We note that for purely odd-parity surface magnetism, $d_e=0$, so the symmetries in $H_{\boldsymbol{n}}$ already forbid a net surface magnetization. For purely even or hybrid parity, an additional symmetry constraint is needed to enforce compensation.

We applied these symmetry criteria to systematically classify the surface magnetism in coplanar and noncoplanar SSGs. The number of SSGs is infinite in noncollinear cases. We restrict the enumeration to noncollinear SSGs up to 12 times crystal unit cell~\cite{Jiang2024Enumeration,Song2026Unified}, which includes 2854 coplanar SSGs and 12838 noncoplanar SSGs with vanished NSS in bulk. For each SSG, we examined surfaces with lowest Miller indices (100), (010) and (001). Table~\ref{tab1} summarizes the classification. Tables~S1 and S2 in Sec.~I of the Supplemental Material~\cite{supp} give the surface classifications for coplanar and noncoplanar SSGs, respectively. Among the SSGs screened, 727 coplanar and 3884 noncoplanar SSGs support odd-parity surface magnetism on at least one of the low-index surfaces. The obtained surface odd-wave magnetism is unique for noncollinear antiferromagnets, since in collinear antiferromagnets, each spin channel has an effective time-reversal symmetry that permits only even-parity NSS. Our results also show that even-parity surface magnetism can emerge in coplanar and noncoplanar antiferromagnets, where its parity is enforced by nontrivial SSG operations. It is also possible to realize either odd- or even-parity NSS by selecting the normal direction of surface. These symmetry results provide guidance for identifying unconventional surface magnetism in noncollinear antiferromagnets.

\begin{table}[t]
\caption{\label{tab1}Summary of surface magnetism in noncollinear antiferromagnets without bulk NSS. CP and NCP denote coplanar and noncoplanar antiferromagnets, respectively. The third column gives the number of spin space groups (SSGs) in each bulk symmetry class. The last three columns count the SSGs for which at least one of the three surfaces, i.e., the $(100)$, $(010)$, and $(001)$ surfaces, exhibits the corresponding type of surface NSS.}
\begin{ruledtabular}
\renewcommand{\arraystretch}{1.2}
\begin{centering}
\begin{tabular}{cccccc}
\multirow{2}{*}{} & \multirow{2}{*}{\begin{cellvarwidth}[t]
\centering
Bulk 

symmetry
\end{cellvarwidth}} & \multirow{2}{*}{Total} & \multicolumn{3}{c}{Surface NSS}\tabularnewline
 &  &  & Purely odd & Purely even & Hybrid\tabularnewline
\hline 
\multirow{3}{*}{CP} & $P$ and $T$ & 1035 & 521 & 249 & 93\tabularnewline
 & $PT$ & 1345 & 0 & 491 & 386\tabularnewline
 & Other & 474 & 206 & 150 & 0\tabularnewline
\hline 
\multirow{3}{*}{NCP} & $P$ and $T$ & 3316 & 2215 & 724 & 362\tabularnewline
 & $PT$ & 7335 & 837 & 1894 & 1590\tabularnewline
 & Other & 2187 & 832 & 519 & 0\tabularnewline
\end{tabular}
\par\end{centering}
\end{ruledtabular}

\end{table}

\begin{figure}
\begin{centering}
\includegraphics[width=9cm]{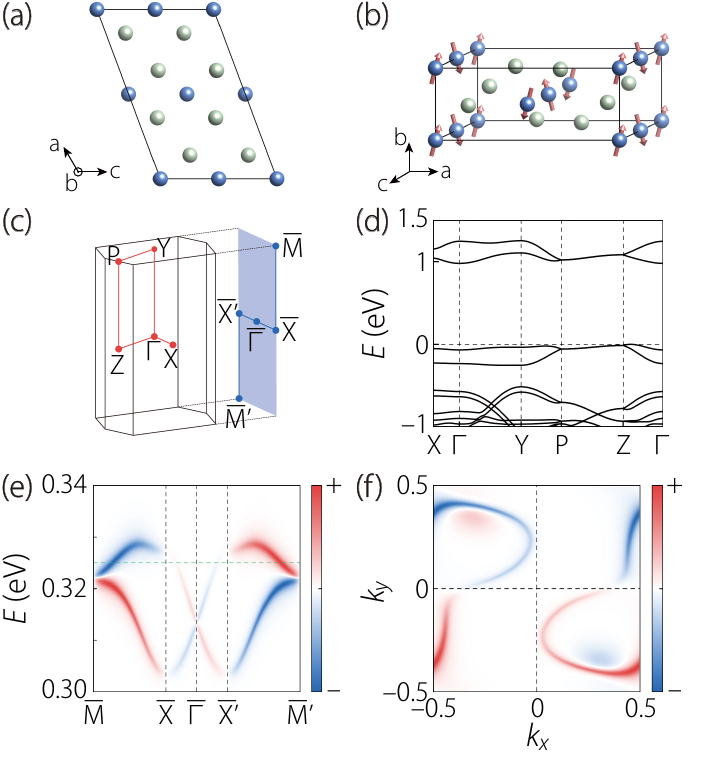}
\par\end{centering}
\caption{\label{fig2}Realization of surface $p$-wave magnetism in coplanar antiferromagnetic CuSe$_2$O$_5$. (a) Crystal structure and (b) coplanar antiferromagnetic order of CuSe$_{2}$O$_{5}$. The oxygen atoms are not shown for clarity. (c) Bulk Brillouin zone and projected (001) surface Brillouin zone, with the bulk and surface high-symmetry paths indicated in red and blue, respectively. (d) Calculated band structure of bulk. (e) Calculated spin density of states $\mathcal{N}_z$ along high-symmetry path at (001) surface. (f) Calculated spin-resolved Fermi surface at (001) surface at the chemical potential of $0.325$~eV as indicated by green line in (e). }
\end{figure}

\textcolor{blue}{\textit{Coplanar surface odd-wave magnetism}}---We first consider the realization of surface odd-wave magnetism in coplanar antiferromagnets. As shown above, the momentum-preserve operations determine which components of the surface NSS can be nonzero, while a single representative momentum-reverse operation $h$ determines their parity. For coplanar magnets with magnetic moments lying in the $xy$ plane in spin space, $h$ can be chosen as the spin-only operation $\{TC_{2z}\|1\}$. This operation requires $\Delta s_z$ with odd parity and $\Delta s_x$ and $\Delta s_y$ to be even. If the momentum-preserve operations at a surface with normal $\boldsymbol{n}$ allow a nonzero $\Delta s_z$ and forbid the other two components, the surface supports odd-wave magnetism.

As an example, we consider the antiferromagnet CuSe$_2$O$_5$~\cite{Choi2011Critical,Herak2013Magnetic}, as shown in Fig.~\ref{fig2}(a), whose nonmagnetic structure belongs to the monoclinic space group $C2/c$ (No.~15). The neutron diffraction measurements establish a coplanar antiferromagnetic state in which the ordered spin moments of Cu lie in the $ab$ plane~\cite{Herak2013Magnetic}, as shown in Fig.~\ref{fig2}(b). The SSG of this magnetic state is 15.2.2.9.P. As given in Table~S1 of the Supplemental Material~\cite{supp}, the $(001)$ surface supports odd-wave magnetism.

The nontrivial part of the bulk SSG is generated by $\{C_{2z}\|(\boldsymbol{a}+\boldsymbol{b})/2\}$, $\{1\|P\}$, and $\{C_{2x}\|M_y|\boldsymbol{c}/2\}$. Together with the spin-only group, these generators yield an antiunitary inversion symmetry that forbids bulk NSS. The nontrivial parts of the $(100)$ and $(010)$ surface SSGs are generated by $\{C_{2x}\|M_y|\boldsymbol{c}/2\}$ and $\{C_{2x}\|C_{2y}|\boldsymbol{c}/2\}$, respectively. We exclude these two surfaces because their symmetries allow a net magnetization. At the $(001)$ surface, the nontrivial part of the surface SSG is generated by $\{C_{2z}\|(\boldsymbol{a}+\boldsymbol{b})/2\}$, which together with the spin-only group symmetry enforce compensated surface magnetization. The generator of $H_{\boldsymbol{n},0}$ is given by $\{C_{2z}\|(\boldsymbol{a}+\boldsymbol{b})/2\}$. It forbids $\Delta s_x$ and $\Delta s_y$, leaving $\Delta s_z$ as the only symmetry-allowed component, with $p$-wave symmetry at leading order. These results agree with Table~S1 of the Supplemental Material~\citep{supp}.

We then performed first-principles calculations for CuSe$_2$O$_5$. The calculated Cu magnetic moments agree with the experimental results~\citep{supp,Herak2013Magnetic}. The bulk band structure in Fig.~\ref{fig2}(d) shows an insulating state with a band gap of $0.98$~eV. The bulk bands are spin degenerate throughout the Brillouin zone. Figure~\ref{fig2}(e) shows the $z$ component of the surface spin density of states $\mathcal{N}_z$, along a high-symmetry path. The surface states near the Fermi level exhibit notable NSS. The spin-resolved Fermi surface for the $(001)$ surface shows a $p$-wave pattern in the $z$ component [Fig.~\ref{fig2}(f)], while the $x$ and $y$ components vanish. These calculations confirm the prediction of odd-wave magnetism at the $(001)$ surface of CuSe$_2$O$_5$.

\textcolor{blue}{\textit{Noncoplanar surface odd-wave magnetism}}---Our SSG-based classification has shown that surface odd-wave magnetism can also emerge in noncoplanar antiferromagnets. In this case, the spin-only group consists solely of the identity. Nevertheless, a nontrivial SSG operation can serve as the representative momentum-reverse operation.

\begin{figure}
\begin{centering}
\includegraphics[width=9cm]{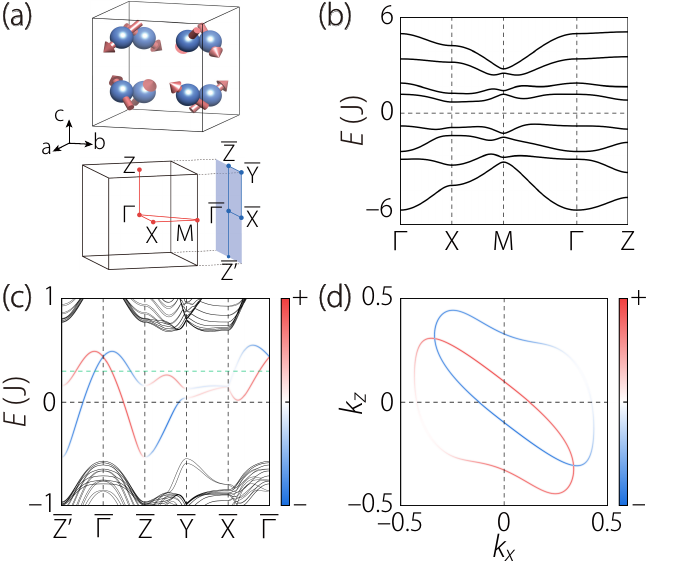}
\par\end{centering}
\caption{\label{fig3}Realization of surface $p$-wave magnetism in noncoplanar antiferromagnetic model system. (a) Schematic of the eight magnetic sites in unit cell and the schematic of bulk and $(010)$ surface Brillouin zone. (b) Calculated band structure in bulk. (c) The distribution of spin expectation value $s_y$ in a $(010)$ slab. (d) Calculated spin-resolved Fermi surface at the chemical potential of 0.3 as indicated by green line in (c). The model parameters are $t_x=0.9$, $t_x^{\prime}=1$,
$t_y=1$, $t_y^{\prime}=0.8$, $t_z=0.4$, and $t_z^{\prime}=0.9$,
all in units of $J$.}
\end{figure}

As an example, we consider a model on a cubic lattice, shown in Fig.~\ref{fig3}(a). The model has eight magnetic sites per unit cell at $(\sigma_{x}x,\sigma_{y}x,\sigma_{x}x+\xi/2)$, where $\xi=0,1$, $(-1)^{\xi}\sigma_{x}=\pm 1$ labels the two buckled atomic layers stacked along $z$, and $\sigma_{x},\sigma_{y}=\pm1$ label the sites within each layer. The corresponding magnetic moments are along the directions of $((-1)^{\xi}\sigma_{y},\sigma_{x},(-1)^{\xi}\sigma_{x})$. The model belongs to SSG 10.2.4.10, which is generated by $\{ C_{2y}||\boldsymbol{c}/2\}$, $\{ T||P\}$, and $\{ C_{2x}||C_{2y}\}$. According to Table~S2~\citep{supp}, this SSG supports odd-parity magnetism at the $(010)$ surface.

The $(100)$ surface SSG is generated by $\{ TC_{2x}||M_{y}\}$ and $\{ C_{2y}||\boldsymbol{c}/2\}$, while the $(001)$ surface SSG is generated by $\{ TC_{2x}||M_{y}\}$. The symmetries of these two surfaces allow a net magnetization, so we exclude them from our analysis of symmetry-enforced compensated surfaces. The $(010)$ surface SSG is generated by $\{ C_{2y}||\boldsymbol{c}/2\}$ and $\{ C_{2x}||C_{2y}\}$, which together forbid a net surface magnetization. The momentum-preserve subgroup is generated by $\{ C_{2y}||\boldsymbol{c}/2\}$, which allows only nonzero $y$ component of the surface NSS. The representative momentum-reverse operation $\{ C_{2x}||C_{2y}\}$ requires this component to be odd parity. We also find the symmetry-allowed NSS at $(010)$ surface exhibits leading $p$-wave pattern. These results agree with the classification obtained in Table~S2~\citep{supp}.

The minimal Hamiltonian for this noncoplanar model system is given by 
\begin{eqnarray}
\mathcal{H} & = & \mathcal{H}_{0}+J\left(-\mu_{z}\nu_{z}\lambda_{z}s_{x}+\mu_{z}s_{y}-\lambda_{z}s_{z}\right),
\end{eqnarray}
where the last term accounts for the exchange interaction of the noncoplanar configuration, and the nonmagnetic part of the Hamiltonian is given by 
\begin{eqnarray}
\mathcal{H}_{0} & = & \left(t_{x}+t^{\prime}_{x}e^{ik_{x}a}\right)\mu_{+}+\left(t_{y}+t^{\prime}_{y}e^{-ik_{y}a}\right)\nu_{+}\nonumber \\
 &  & \;\;+t_{z}\left(1+e^{-ik_{z}a}\right)\lambda_{+}\nonumber \\
 &  & \;\;+t^{\prime}_{z}e^{ik_{x}a}\mu_{+}\left(\lambda_{+}+e^{ik_{z}a}\lambda_{-}\right)+\mathrm{H.c.}\label{h0}
\end{eqnarray}
Here, $a$ is the lattice constant, and $\mu$, $\nu$, $\lambda$, and $s$ are four sets of Pauli matrices, with $\lambda$ denoting the two buckled layers, $\mu$ and $\nu$ together denoting the four magnetic sites within each layer, and $s$ denoting the spin degrees of freedom. The first line in Eq.~(\ref{h0}) describes intralayer hopping, with the first term describing alternating hopping along $x$ with amplitudes $t_{x}$ and $t^{\prime}_{x}$. Similarly, the second term describes alternating intralayer hopping along $y$. The $t_{z}$ and $t^{\prime}_{z}$ terms describe two types of hopping between layers.

As shown in Fig.~\ref{fig3}(b), the bulk bands are spin degenerate throughout the Brillouin zone, as required by $\{ T||P\}$ symmetry. To calculate the $(010)$ surface spectrum, we use a finite slab with open boundary conditions along the $y$ direction. Figure~\ref{fig3}(c) shows the calculated surface bands and their $y$ component spin expectation values, revealing nonzero NSS at generic momenta. The calculated $x$ and $z$ components are negligible, consistent with the constraint imposed by $\{ C_{2y}||\boldsymbol{c}/2\}$ (see Fig.~S4 of the Supplemental Material~\cite{supp}). The spin-resolved Fermi surface in Fig.~\ref{fig3}(d) exhibits a $p$-wave spin pattern, consistent with the odd parity enforced by $\{ C_{2x}||C_{2y}\}$.

\textcolor{blue}{\textit{Discussion}}---In conclusion, we have systematically classified the unconventional surface
magnetism in noncollinear antiferromagnets with vanishing
bulk NSS. In doing so, we identified surface odd-wave magnetism in both coplanar and noncoplanar antiferromagnets with vanishing bulk NSS, where unconventional magnetism arises solely at the surface. Surface $p$-wave magnetism is explicitly demonstrated in the coplanar antiferromagnet CuSe$_2$O$_5$ and in a noncoplanar model system.

To facilitate the investigation of antiferromagnetic materials exhibiting unconventional surface odd-wave magnetism, we screened the MAGNDATA database~\cite{Gallego2016MAGNDATA} based on our results in Tables~S1 and S2. We find that 97 coplanar and 38 noncoplanar materials satisfy the symmetry criteria. In each of these candidate materials, odd-wave magnetism is allowed by symmetry on at least one surface with compensated surface magnetization (Sec.~V of the Supplemental Material~\cite{supp}).

As another example, we consider the coplanar antiferromagnetic CoSO$_4$~\citep{Frazer1962Antiferromagnetic}. It belongs to the SSG 63.2.2.62.P, which forbids bulk NSS. For its (001) surface, $H_{\boldsymbol{n},0}$ is generated by $\bigl\{ C_{2x}||\left(\boldsymbol{a}+\boldsymbol{b}\right)/2\bigr\}$, allowing the $x$ component of the surface NSS, whose leading-order term has $p$-wave pattern. The corresponding first-principles results are presented in Sec.~III.2 of the Supplemental Material~\cite{supp}. The proposed unconventional surface odd-wave magnetism in noncollinear antiferromagnets can be probed experimentally by the surface sensitive measurements such as the spin-resolved ARPES~\cite{Krempasky2024Altermagnetic,Liu2024Absence,Song2025Altermagnets}.

\textcolor{blue}{\textit{Acknowledgments}}---This work is supported by the Australian Research Council Discovery Early Career Researcher Award (Grant No. DE240100627) and the Australian Research Council Discovery Project (Grant No. DP260102992). X.W. and Z.C. acknowledge the computational resources from the National Computational Infrastructure (NCI), which were allocated from the National Computational Merit Allocation Scheme supported by the Australian Government.

\textcolor{blue}{\textit{Data availability}}---The data that support the findings of this article are not publicly available. The data are available from the authors upon reasonable request.

\bibliography{ref}

\end{document}